\documentclass[pdflatex,sn-mathphys-num]{sn-jnl}

\usepackage[T1]{fontenc}
\usepackage{amsmath,amssymb,amsfonts,mathtools,bm}
\usepackage{booktabs}
\usepackage[title]{appendix}
\usepackage{microtype}

\theoremstyle{thmstyleone}
\newtheorem{theorem}{Theorem}
\newtheorem{proposition}[theorem]{Proposition}

\newcommand{\Is}{\ensuremath{\mathcal I}}
\newcommand{\Js}{\ensuremath{\mathcal J}}
\newcommand{\Ds}{\ensuremath{\mathcal D_{\!W}}}
\newcommand{\Ss}{\ensuremath{\mathcal S}}
\newcommand{\DelS}{\ensuremath{\Delta_{\Sigma}}}
\newcommand{\mueff}{\ensuremath{\mu_{\rm split}}}

\begin{document}

\title[Dynamical Weyl Degeneracy in Bianchi I]{Dynamical Weyl Degeneracy in Bianchi I Cosmology}

\author*[1,2]{\fnm{Luigi} \sur{Tedesco}}\email{luigi.tedesco@ba.infn.it}

\affil*[1]{\orgname{Universit\`a degli studi di Bari}, \orgdiv{Dipartimento di Fisica}, \orgaddress{\street{via Amendola 173}, \postcode{70126}, \city{Bari}, \country{Italy}}}
\affil[2]{\orgname{INFN di Bari}, \orgaddress{\street{via Amendola 173}, \postcode{70126}, \city{Bari}, \country{Italy}}}

\abstract{We study a single problem for the Weyl tensor in diagonal Bianchi I cosmology: the dynamical formation and persistence of a repeated Weyl eigenvalue in the presence of an isotropic perfect fluid. The calculation is exact and nonperturbative. The electric-Weyl eigenvalue gaps factor into a shear difference and the remaining directional Hubble rate, which allows the Weyl discriminant to be reduced to a product of a purely shear factor and the square of the directional-expansion product. We derive a closed evolution equation for that product and an exact first-order equation for each Weyl-eigenvalue gap. Both are driven by the same effective source combination. This yields a contact-order theorem: successive vanishing time derivatives of the effective source at the event generate quadratic, quartic, sextic, and higher even-order contacts of the scalar Weyl discriminant with the Petrov-D surface. For a nonstationary barotropic event, the first three cases probe successively the value, first derivative, and second derivative of the equation of state at the effective stiff point. Finally, we prove that a genuinely triaxial Petrov-D degeneracy can persist on an open interval only for an effectively stiff source and integrate the persistent branches explicitly. For vanishing cosmological constant, the positive-effective-density power-law branch is the known Jacobs stiff-fluid subset; the exceptional zero-mean-expansion (constant-volume) branch requires negative effective density. No new metric is claimed.}


\maketitle

\noindent\textbf{ORCID:} \href{https://orcid.org/0000-0001-6508-2658}{0000-0001-6508-2658}\par

\section{Introduction}
\label{sec:intro}

The trace-free conformal curvature now described by the Weyl tensor has its historical roots in Weyl's work on infinitesimal geometry and gravitation \cite{Weyl1918a,Weyl1918b,Weyl1922}; for a historical discussion of Weyl's contribution and its later reception in general relativity, see also Ref.~\cite{Ehlers2009Weyl}.  The observer split of this curvature into electric and magnetic tidal fields goes back to Matte and to the early gravito-electromagnetic developments of Bel \cite{Matte1953,Bel1962}; modern invariant and spinorial formulations make precise how these fields encode the algebraic content of the Weyl tensor \cite{PenroseRindler1984,Hall2004}.  The Petrov classification supplies the corresponding invariant classification by principal null directions and Weyl eigenvalue degeneracies \cite{Petrov2000,Pirani1957,Penrose1960,NewmanPenrose1962,StephaniBook,BiniGeralicoJantzen2023,ZakharyVuCarminati2003}.  Einstein's equations determine the Ricci curvature algebraically from matter, while the Weyl field is propagated by the differential Bianchi identities \cite{WaldBook,Ellis1971,EllisMaartensMacCallum2012}.  The distinction is essential here: the calculation below asks how an effective source built from matter and the cosmological constant can control the \emph{evolution} of a Weyl eigenvalue degeneracy without identifying the Weyl tensor algebraically with the energy--momentum tensor.

Bianchi I is the minimal exact model in which this question is nontrivial.  It is spatially homogeneous and intrinsically flat on the homogeneous hypersurfaces, but it retains three independent directional expansion rates.  To fix the notation already used in this Introduction, let $a_i(t)$ denote the three directional scale factors and let $H_i\equiv\dot a_i/a_i$ be their directional Hubble rates, where the overdot denotes differentiation with respect to comoving proper time $t$.  We denote the Weyl tensor by $C_{abcd}$, the comoving unit timelike four-velocity by $u^a$, the electric Weyl tensor (for the $(+---)$ convention adopted below) by $E_{ab}\equiv-C_{acbd}u^c u^d$, and its three principal spatial eigenvalues by $E_i$.  Hence spatial curvature does not compete with shear, while anisotropic kinematics can still generate a nonzero, generically type-I Weyl tensor.  Exact Bianchi-I dynamics, its stiff-fluid solutions, isotropization properties, and directional Hubble evolution are classical subjects \cite{EllisMacCallum1969,Jacobs1968,Thorne1967,RyanShepley1975,WainwrightEllis1997,EllisVanElst1999,RussellKilincPashaev2014}.  The Bianchi-I framework has also been used in previous work involving the present author to constrain anisotropic extensions of the cosmological-constant plus cold-dark-matter ($\Lambda$CDM) model, to relate ellipsoidal expansion to cosmic shear, and to test possible anisotropic contributions to the Hubble tension \cite{AkarsuKumarSharmaTedesco2019,Tedesco2024,Tedesco2026}.  Directional turning points, at which one $H_i$ changes sign, continue to arise in modern studies of anisotropic cosmology \cite{BenDayanHadadSrivastava2025}; related nonsingular Bianchi-I bounce dynamics also provides a useful modern comparison \cite{McNamaraSainiSingh2023}.  For the diagonal perfect-fluid model used below the comoving Weyl tensor is purely electric; the relevant literature spans the early electric/magnetic split, covariant formulations, algebraic classifications, and recent structural results on purely electric curvature \cite{Trumper1965,StewartEllis1968,MaartensBassett1998,McIntoshArianrhodWadeHoenselaers1994,FerrandoSaez2002,HervikOrtaggioWylleman2013,deKok2026}.

Silent-universe analyses establish closely related integrability and uniqueness results for purely electric cosmological dynamics \cite{MatarresePantanoSaez1994,vanElstUgglaLesameEllis1997,Sopuerta1997,WyllemanVanDenBergh2006}, while the distinction between tidal isotropy and expansion isotropy has also been examined directly \cite{DiasGomesMello2023}.  The closest previous results nevertheless address a different question.  Purely electric and Petrov-D perfect fluids have been classified under various kinematical and matter assumptions \cite{BarnesRowlingson1989,CarminatiWainwright1985,Wainwright1977,WyllemanVanDenBergh2007,LozanovskiCarminati2002,Wylleman2009}; within Bianchi I, the locally rotationally symmetric (LRS) subclass provides the familiar persistent type-D route, while broader classifications show that algebraic speciality need not be identified with LRS in general \cite{GoodeWainwright1986,TsamparlisApostolopoulos2000,MacCallum2021,SaezMengualFerrando2024}; and scalar speciality measures, beginning with the speciality index of Baker and Campanelli, have been used to follow algebraic speciality, Kasner/Belinski--Khalatnikov--Lifshitz (BKL) dynamics, and curvature degeneracies \cite{BakerCampanelli2000,Case1968,Cherubini2004,Cherubini2005,BiniCherubiniJantzen2007,Owen2010,CarminatiMcLenaghan1991,FerrandoSaez1997,ColeyHervikPelavas2009,WyllemanColeyMcNuttAadne2020,CostaWyllemanNatario2021,Dragasevic2025}.  These results establish the algebraic and dynamical background, but they do not, as far as our targeted literature search has found, formulate a local non-LRS Petrov-D event as a signed Weyl-eigenvalue crossing whose order is fixed by successive derivatives of the matter equation of state.  The known Jacobs metric will also reappear below only as a check of the persistent limit, not as a new solution.

Our question is therefore deliberately narrow: \emph{what controls, locally and dynamically, the formation, lifting, and persistence of a repeated Weyl eigenvalue in a triaxial Bianchi-I universe?}  We denote by $\rho$ the perfect-fluid energy density, by $p$ its isotropic pressure, and by $\Lambda$ the cosmological constant, and introduce the single effective-source combination
\begin{equation}
 \mueff\equiv\frac{\rho-p}{2}+\Lambda.
 \label{eq:mudef}
\end{equation}
The standard directional Bianchi-I equation will show that $\mueff$ drives a stalled principal expansion rate.  The new part of the calculation begins when this standard equation is combined with the exact electric-Weyl spectrum.  We derive (i) the signed factorization $E_i-E_j=(H_i-H_j)H_k$; (ii) the invariant factorization of the Weyl discriminant into a shear discriminant and $(H_1H_2H_3)^2$; (iii) a closed first-order splitting equation for each Weyl-eigenvalue gap; (iv) a next-to-leading local normal form together with an arbitrary-order contact theorem near type D; (v) an equation-of-state-jet formula that identifies which derivative of $p(\rho)$ controls each higher-order contact; and (vi) a rigidity result showing that a triaxial type-D degeneracy can persist on an open interval only when the effective source is stiff.  The individual Bianchi-I field equations and the Jacobs family are established results; the novelty claimed here is this chain of exact spectral and dynamical relations and the consequences derived from it.

Throughout we set $c=1$ and $8\pi G=1$, where $c$ is the speed of light and $G$ is Newton's gravitational constant, and use metric signature $(+,-,-,-)$.  Spacetime indices $a,b,c,\ldots$ run from $0$ to $3$, while $i,j,k=1,2,3$ label the three principal spatial directions.  Repeated spacetime tensor indices are summed unless explicitly stated otherwise; repeated directional labels $i,j,k$ are not summed unless a sum or product sign is displayed.  For spacetime coordinates $x^a$ we write $\partial_a\equiv\partial/\partial x^a$, $\Gamma^{a}{}_{bc}$ for the Levi-Civita Christoffel symbols, and an overdot for $d/dt$.  Our Riemann convention is
\begin{equation}
 R^{a}{}_{bcd}=\partial_c\Gamma^{a}{}_{db}-\partial_d\Gamma^{a}{}_{cb}
 +\Gamma^{a}{}_{ce}\Gamma^{e}{}_{db}-\Gamma^{a}{}_{de}\Gamma^{e}{}_{cb},
 \label{eq:Riemannconvention}
\end{equation}
and the Einstein equations are written
\begin{equation}
 G_{ab}-\Lambda g_{ab}=T_{ab},
 \label{eq:EFEconvention}
\end{equation}
where $g_{ab}$ is the spacetime metric, $g^{ab}$ its inverse, $R_{ab}\equiv R^{c}{}_{acb}$ the Ricci tensor, $R\equiv g^{ab}R_{ab}$ the Ricci scalar, $G_{ab}\equiv R_{ab}-\tfrac12Rg_{ab}$ the Einstein tensor, and $T_{ab}$ the matter energy-momentum tensor.  The perfect-fluid four-velocity $u^a$ is normalized by $u^a u_a=+1$ and
\begin{equation}
 T_{ab}=(\rho+p)u_a u_b-pg_{ab}.
 \label{eq:Tconvention}
\end{equation}
With these conventions the physical Bianchi-I constraint retains the form $H_1H_2+H_2H_3+H_3H_1=\rho+\Lambda$.  The symbol $C_{abcd}$ denotes the Weyl tensor.  For its electric part we use $E_{ab}\equiv- C_{acbd}u^c u^d$.  On the local rest space we use the positive-definite spatial metric $\gamma_{ab}\equiv u_a u_b-g_{ab}$, with inverse $\gamma^{ab}$ on that three-dimensional space; all spatial traces and eigenvalues below are understood with this metric.  Thus, in a comoving orthonormal tetrad, $E_i=E_{\hat i\hat i}=-C_{\hat i\hat0\hat i\hat0}$.

The paper is organized as follows.  In Sect.~\ref{sec:field} we introduce only the Bianchi-I identities that are required for the subsequent calculation, including the directional Hubble equations, shear evolution, and the electric-Weyl eigenvalues.  In Sect.~\ref{sec:new} we develop the central new results: the signed Weyl-eigenvalue factorization, the factorized scalar discriminant, the exact effective-source-driven splitting equation, the next-to-leading local normal form near a Petrov-D event, and the contact-order/equation-of-state-jet correspondence.  In Sect.~\ref{sec:persistent} we determine the conditions under which a non-LRS type-D degeneracy can persist on an open interval and integrate the resulting effectively stiff branch.  Section~\ref{sec:discussion} discusses the physical meaning, scope, and limitations of the new relations, while Sect.~\ref{sec:conclusion} summarizes the main results and their distinction from the established Bianchi-I and Petrov literature.  The appendices provide independent derivations and algebraic checks of the electric-Weyl spectrum, discriminant factorization, persistent branch, and contact-order theorem.

\section{Known Bianchi-I identities used below}
\label{sec:field}

Consider comoving coordinates $(t,x,y,z)$ and positive directional scale factors $a_i(t)$.  The diagonal Bianchi-I line element is
\begin{equation}
 ds^2=dt^2-a_1^2(t)dx^2-a_2^2(t)dy^2-a_3^2(t)dz^2,
 \label{eq:metric}
\end{equation}
with
\begin{equation}
 H_i=\frac{\dot a_i}{a_i},\qquad
 a=(a_1a_2a_3)^{1/3},\qquad
 H=\frac13(H_1+H_2+H_3),
 \label{eq:Hdefs}
\end{equation}
and shear eigenvalues
\begin{equation}
 \sigma_i=H_i-H,\qquad \sum_i\sigma_i=0,
 \qquad
 \sigma^2=\frac12\sum_i\sigma_i^2.
 \label{eq:sigdef}
\end{equation}
We call the shear state \emph{triaxial} when the three $\sigma_i$ are pairwise distinct.
For a comoving perfect fluid obeying Eq.~\eqref{eq:Tconvention}, the relevant Einstein and conservation equations can be written as
\begin{align}
 H_1H_2+H_2H_3+H_3H_1&=\rho+\Lambda,
 \label{eq:dirHamiltonian}\\
 \dot\rho+3H(\rho+p)&=0,
 \label{eq:conservation}\\
 \frac{d}{dt}(H_i-H_j)+3H(H_i-H_j)&=0.
 \label{eq:diffH}
\end{align}
The shear-difference equation~\eqref{eq:diffH} will be particularly useful below.  It gives
\begin{equation}
 \dot\sigma_i+3H\sigma_i=0,
 \qquad
 \Sigma_i\equiv a^3\sigma_i=\mathrm{constant},
 \qquad
 \sum_i\Sigma_i=0.
 \label{eq:SigmaConst}
\end{equation}
The spatial Einstein equations imply the less familiar but crucial directional equation
\begin{equation}
 \dot H_i+3HH_i=\mueff.
 \label{eq:Hidirectionalevol}
\end{equation}
Equivalently, the trace of Eq.~\eqref{eq:EFEconvention} gives $R=-\rho+3p-4\Lambda$, and substitution into any spatial Einstein component yields Eq.~\eqref{eq:Hidirectionalevol}.  No division by $H$ is involved, so the equation remains valid also in the $H=0$ sector considered in Sect.~\ref{sec:persistent}.
Thus every principal expansion rate is driven by the same scalar source.  This equation already has a direct physical interpretation.  A zero of $H_i$ is an instantaneous halt of the expansion or contraction of the $i$th principal scale factor.  At such an event the damping term $3HH_i$ disappears and
\begin{equation}
 \dot H_i\big|_{H_i=0}=\mueff.
 \label{eq:turningacceleration}
\end{equation}
Consequently $\mueff$ is the signed acceleration of the stalled principal scale factor at this stationary event.  When the zero of $H_i$ is transverse, the event is a genuine directional turning point; higher-order zeros can instead represent tangential stalls without a sign change.  For $\Lambda=0$, ordinary fluids with $p<\rho$ give $\mueff>0$, an exactly stiff fluid $p=\rho$ gives $\mueff=0$, and a super-stiff local equation of state gives $\mueff<0$.  The same combination will be shown below to control the splitting of a repeated Weyl eigenvalue.  The directional kinematics and the algebraic type of the free gravitational field are therefore driven by the same effective source quantity.

The magnetic Weyl tensor, defined here by $B_{ab}\equiv-{}^\star C_{acbd}u^c u^d$ with ${}^\star C_{acbd}\equiv\tfrac12\epsilon_{ac}{}^{ef}C_{efbd}$ and $\epsilon_{abcd}$ the spacetime volume form, vanishes for the diagonal comoving Bianchi-I congruence.  The electric part is diagonal in the same eigenframe as the shear.  We denote by $E_i$ the three eigenvalues of the corresponding spatial tidal operator, with indices raised by the inverse positive-definite rest-space metric $\gamma^{ab}$ defined above.  The shear propagation equation gives
\begin{equation}
 E_i=H\sigma_i-\sigma_i^2+\frac23\sigma^2.
 \label{eq:Ei}
\end{equation}
We use the trace over the three-dimensional rest space to define
\begin{equation}
 \Is=\frac12\operatorname{tr}(E^2),\qquad
 \Js=-\frac16\operatorname{tr}(E^3),\qquad
 \Ds\equiv\Is^3-27\Js^2.
 \label{eq:IJ}
\end{equation}
For three real trace-free eigenvalues,
\begin{equation}
 4\Ds=\prod_{i<j}(E_i-E_j)^2.
 \label{eq:cubicdisc}
\end{equation}
A nonzero purely electric Weyl tensor is therefore type D precisely when two $E_i$ coincide.  In physical terms, the three $E_i$ are the principal eigenvalues of the trace-free tidal field measured by the comoving observers.  A repeated eigenvalue means that the free gravitational field has become tidally degenerate in a two-dimensional principal subspace, even if the expansion itself remains fully triaxial.  This distinction is essential for the present paper: Petrov-D degeneracy is a statement about the Weyl tidal operator, not by itself a statement of local rotational symmetry of the full spacetime.  Equations~\eqref{eq:Hidirectionalevol}--\eqref{eq:cubicdisc} contain all of the standard input needed below; the remainder of the paper develops consequences that are not part of the usual Bianchi-I presentation.

\section{Exact dynamics of Weyl degeneracy}
\label{sec:new}

\subsection{Signed Weyl gaps and the discriminant normal form}

The calculation in this section is the central new part of the paper.  The field equations in Sect.~\ref{sec:field}, the purely electric character of diagonal Bianchi I, and the existence of the Jacobs family are established results.  What is added here is an exact reduction of the \emph{Weyl-eigenvalue degeneracy itself} to a signed one-dimensional crossing problem and the derivation of a next-to-leading invariant local normal form of that crossing.

Let
\begin{equation}
 D_{ij}\equiv H_i-H_j=\sigma_i-\sigma_j,
 \qquad
 \delta E_{ij}\equiv E_i-E_j.
 \label{eq:DijdeltaEdef}
\end{equation}
Subtracting Eq.~\eqref{eq:Ei} for two different eigenvalues gives, without approximation,
\begin{align}
 \delta E_{ij}
 &=H(\sigma_i-\sigma_j)-(\sigma_i^2-\sigma_j^2)\nonumber\\
 &=(\sigma_i-\sigma_j)\left[H-(\sigma_i+\sigma_j)\right].
 \label{eq:gapderive1}
\end{align}
Trace-freeness of the shear implies $\sigma_i+\sigma_j=-\sigma_k$, and therefore
\begin{equation}
 H-(\sigma_i+\sigma_j)=H+\sigma_k=H_k.
 \label{eq:gapderive2}
\end{equation}
The exact signed gap is thus
\begin{equation}
 \delta E_{ij}=D_{ij}H_k,
 \qquad (i,j,k)\ \hbox{cyclic}.
 \label{eq:gapfactor}
\end{equation}
This relation is stronger than the usual statement that LRS Bianchi I is algebraically special.  If the shear is genuinely triaxial, $D_{ij}\neq0$, two tidal eigenvalues can still coincide at a single event, and the condition is simply $H_k=0$.  The repeated Weyl eigenvalue is therefore tied to a directional stationary event even though the shear eigenvalues remain distinct; for a transverse zero of $H_k$ this stationary event is a genuine directional turning point.

To pass from this signed statement to an invariant scalar statement, define
\begin{equation}
 \Delta_\sigma\equiv\prod_{i<j}(\sigma_i-\sigma_j)^2,
 \qquad
 \Pi\equiv H_1H_2H_3.
 \label{eq:DeltaPi}
\end{equation}
For the real trace-free electric-Weyl operator,
\begin{equation}
 4\Ds=\prod_{i<j}(E_i-E_j)^2
 \label{eq:cubicdiscnew}
\end{equation}
and using Eq.~\eqref{eq:gapfactor} for the three pairs gives, step by step,
\begin{align}
 4\Ds
 &=D_{12}^2H_3^2\,D_{23}^2H_1^2\,D_{31}^2H_2^2\nonumber\\
 &=\left(D_{12}D_{23}D_{31}\right)^2
   \left(H_1H_2H_3\right)^2\nonumber\\
 &=\Delta_\sigma\Pi^2,
 \label{eq:discsteps}
\end{align}
that gives
\begin{equation}
 \Ds=\frac14\Delta_\sigma\Pi^2.
 \label{eq:localdisc}
\end{equation}
The two factors have sharply different roles.  $\Delta_\sigma=0$ is the familiar LRS route associated with shear degeneracy.  In the triaxial sector $\Delta_\sigma>0$, the Petrov-D condition reduces instead to $\Pi=0$.  At a regular event, this means that exactly one directional Hubble rate vanishes.

The new dynamical content appears when Eq.~\eqref{eq:gapfactor} is differentiated.  Equation~\eqref{eq:diffH} gives
\begin{equation}
 \dot D_{ij}=-3HD_{ij},
 \label{eq:Dijevol}
\end{equation}
and Eq.~\eqref{eq:Hidirectionalevol} gives $\dot H_k=\mueff-3HH_k$.  Therefore
\begin{align}
 \dot{\delta E}_{ij}
 &=\dot D_{ij}H_k+D_{ij}\dot H_k\nonumber\\
 &=-3HD_{ij}H_k+D_{ij}(\mueff-3HH_k)\nonumber\\
 &=D_{ij}\mueff-6H\delta E_{ij}.
 \label{eq:gapODEderive}
\end{align}
Thus each signed Weyl gap obeys the exact first-order equation
\begin{equation}
 \dot{\delta E}_{ij}+6H\delta E_{ij}=D_{ij}\mueff.
 \label{eq:gapODE}
\end{equation}
At a triaxial type-D event $t_D$ generated by $H_k(t_D)=0$, we use a subscript $D$ to denote evaluation at $t=t_D$; thus, for example, $D_{ij,D}\equiv D_{ij}(t_D)$, $(\mueff)_D\equiv\mueff(t_D)$, $a_D\equiv a(t_D)$, $H_D\equiv H(t_D)$, and $\rho_D\equiv\rho(t_D)$,
\begin{equation}
 \left.\dot{\delta E}_{ij}\right|_D
 =D_{ij,D}(\mueff)_D,
 \qquad
 \dot H_{k,D}=(\mueff)_D.
 \label{eq:splittinglaw}
\end{equation}
The same effective source scalar therefore determines both the acceleration of the stalled principal direction and the first signed separation of the repeated tidal eigenvalue.  This is the local mechanism that is not visible in a static Petrov classification.

The scalar product $\Pi$ obeys an equally simple exact equation.  Direct differentiation gives
\begin{align}
 \dot\Pi
 &=\dot H_1H_2H_3+H_1\dot H_2H_3+H_1H_2\dot H_3\nonumber\\
 &=\mueff(H_1H_2+H_2H_3+H_3H_1)-9H\Pi\nonumber\\
 &=(\rho+\Lambda)\mueff-9H\Pi,
 \label{eq:Pievol}
\end{align}
where the Hamiltonian constraint was used only in the last line.  Since $\dot\Delta_\sigma=-18H\Delta_\sigma$, differentiating Eq.~\eqref{eq:localdisc} yields the closed discriminant equation
\begin{equation}
 \dot\Ds+36H\Ds
 =\frac12\Delta_\sigma\Pi(\rho+\Lambda)\mueff.
 \label{eq:Devol}
\end{equation}
At a regular triaxial type-D event $\Pi=0$, Eq.~\eqref{eq:Devol} forces $\dot\Ds=0$.  The scalar discriminant can therefore never cross its zero linearly, even when the signed eigenvalue gap does.  This already anticipates the even-order contact hierarchy derived below.

The reduction can also be written globally in terms of the conserved shear charges.  From Eq.~\eqref{eq:SigmaConst}, define
\begin{equation}
 Q\equiv a^3H,
 \qquad
 H_i=a^{-3}(Q+\Sigma_i).
 \label{eq:QH}
\end{equation}
Multiplying Eq.~\eqref{eq:Hidirectionalevol} by $a^3$ we have
\begin{equation}
 \dot Q=a^3\mueff,
 \label{eq:Qdot}
\end{equation}
thus the three non-LRS type-D levels are the fixed values $Q=-\Sigma_i$; the effective source controls how the single scalar $Q(t)$ moves through them.  Moreover,
\begin{equation}
 D_{ij}=\frac{\Sigma_i-\Sigma_j}{a^3},
 \qquad
 \delta E_{ij}=\frac{(\Sigma_i-\Sigma_j)(Q+\Sigma_k)}{a^6}.
 \label{eq:gapQ}
\end{equation}
Equation~\eqref{eq:gapQ} is an exact integrated solution of Eq.~\eqref{eq:gapODE} and  it shows explicitly that the signed Weyl gap is affine in the same variable $Q$ whose zero levels control the directional stationary events.

Writing
\begin{equation}
 S_2\equiv\frac12\sum_i\Sigma_i^2,
 \qquad
 S_3\equiv\Sigma_1\Sigma_2\Sigma_3,
 \label{eq:S2S3}
\end{equation}
one has
\begin{equation}
 \prod_i(Q+\Sigma_i)=Q^3-S_2Q+S_3.
 \label{eq:spectralpoly}
\end{equation}
If $\DelS\equiv\prod_{i<j}(\Sigma_i-\Sigma_j)^2$, then
\begin{equation}
 \Ds=\frac{\DelS}{4a^{36}}
 \left(Q^3-S_2Q+S_3\right)^2.
 \label{eq:globaldisc}
\end{equation}
This global form makes the distinction from earlier Bianchi-I dynamics precise.  Equations such as \eqref{eq:Hidirectionalevol} and the constants $\Sigma_i$ are standard; the new result is that the Petrov discriminant itself reduces to the square of the cubic whose three roots are exactly the directional-stationarity levels $Q=-\Sigma_i$.

\subsection{Contact-order theorem and the equation-of-state jet}

Let $t_D$ be a regular triaxial type-D event generated by $H_k(t_D)=0$, set $\tau\equiv t-t_D$, and assume nonzero Weyl curvature, $\rho_D+\Lambda\neq0$, and sufficient differentiability of $\mueff$ for the derivatives used below.  Here ``regular'' means that the metric functions, the directional Hubble rates, and the matter variables entering the local expansion are finite and sufficiently differentiable at $t_D$.  The subscript-$D$ convention was defined at the first occurrence of $t_D$ above.  For an integer $n\ge0$, we use $\mathcal O(\tau^n)$ in the standard local sense for terms whose magnitude is bounded by a constant times $|\tau|^n$ sufficiently near $\tau=0$.  Suppose the first nonzero time derivative of $\mueff$ is the $m$th one,
\begin{equation}
 (\mueff)_D=(\dot\mueff)_D=\cdots=
 (\mueff^{(m-1)})_D=0,
 \qquad
 (\mueff^{(m)})_D\neq0,
 \label{eq:muzeroorder}
\end{equation}
where $m=0$ means $(\mueff)_D\neq0$.  To display the calculation rather than only its result, expand
\begin{equation}
 \mueff(t_D+\tau)
 =\frac{(\mueff^{(m)})_D}{m!}\tau^m
 +\frac{(\mueff^{(m+1)})_D}{(m+1)!}\tau^{m+1}
 +\mathcal O(\tau^{m+2})
 \label{eq:muTaylor2}
\end{equation}
and
\begin{equation}
 \frac{a^3(t_D+\tau)}{a_D^3}
 =1+3H_D\tau+\mathcal O(\tau^2).
 \label{eq:a3Taylor2}
\end{equation}
The exact integrating-factor form of the directional equation is
\begin{equation}
 a^3(t)H_k(t)=\int_{t_D}^{t}a^3(s)\mueff(s)\,ds.
 \label{eq:Hkintegral}
\end{equation}
Substituting Eqs.~\eqref{eq:muTaylor2} and \eqref{eq:a3Taylor2} into the integral and dividing by $a^3(t)$ gives the next-to-leading local normal form
\begin{equation}
 H_k(t)=
 \frac{(\mueff^{(m)})_D}{(m+1)!}\tau^{m+1}
 +\frac{(\mueff^{(m+1)})_D-3H_D(\mueff^{(m)})_D}{(m+2)!}\tau^{m+2}
 +\mathcal O(\tau^{m+3}).
 \label{eq:Hkorder}
\end{equation}
The other factor in the signed gap obeys
\begin{equation}
 D_{ij}(t)=D_{ij,D}\left[1-3H_D\tau+\mathcal O(\tau^2)\right].
 \label{eq:Dijlocal}
\end{equation}
Multiplying Eqs.~\eqref{eq:Hkorder} and \eqref{eq:Dijlocal} yields
\begin{align}
 \delta E_{ij}(t)
 &=D_{ij,D}\frac{(\mueff^{(m)})_D}{(m+1)!}\tau^{m+1}\nonumber\\
 &\quad+D_{ij,D}
 \frac{(\mueff^{(m+1)})_D-3(m+3)H_D(\mueff^{(m)})_D}{(m+2)!}\tau^{m+2}
 +\mathcal O(\tau^{m+3}).
 \label{eq:gaporder}
\end{align}
The first line fixes the contact order; the second line shows how expansion damping corrects the first post-contact coefficient.  For the generic case $m=0$, for example,
\begin{align}
 H_k&=(\mueff)_D\tau
 +\frac12\left[(\dot\mueff)_D-3H_D(\mueff)_D\right]\tau^2
 +\mathcal O(\tau^3),\label{eq:Hkgeneric}\\
 \delta E_{ij}&=D_{ij,D}(\mueff)_D\tau
 +\frac12D_{ij,D}\left[(\dot\mueff)_D-9H_D(\mueff)_D\right]\tau^2
 +\mathcal O(\tau^3).
 \label{eq:gapgeneric}
\end{align}
These formulas make explicit that the scalar discriminant loses information contained in the sign of the spectral crossing.

At $t_D$ the Hamiltonian constraint gives $H_iH_j=\rho_D+\Lambda$.  Hence
\begin{equation}
 \Pi=(\rho_D+\Lambda)H_k+\mathcal O(\tau^{m+2}),
 \qquad
 \Delta_\sigma=\Delta_{\sigma,D}+\mathcal O(\tau),
 \label{eq:PiDeltaLocal}
\end{equation}
and Eq.~\eqref{eq:localdisc} immediately gives
\begin{equation}
 \Ds=
 \frac14\Delta_{\sigma,D}(\rho_D+\Lambda)^2
 \left[\frac{(\mueff^{(m)})_D}{(m+1)!}\right]^2
 \tau^{2(m+1)}
 +\mathcal O(\tau^{2m+3}).
 \label{eq:Dorder}
\end{equation}

\begin{theorem}[Contact-order law]
For a regular triaxial type-D event in diagonal Bianchi I with isotropic perfect-fluid stress, if the first nonzero time derivative of $\mueff$ at the event is $(\mueff^{(m)})_D$, then the signed repeated-eigenvalue gap has a zero of order $m+1$, whereas the scalar Weyl discriminant has a zero of order $2(m+1)$.  More explicitly,
\begin{align}
 \left.\frac{d^{m+1}\delta E_{ij}}{dt^{m+1}}\right|_D
 &=D_{ij,D}(\mueff^{(m)})_D,
 \label{eq:gapjet}\\
 \left.\frac{d^{2m+2}\Ds}{dt^{2m+2}}\right|_D
 &=\frac{(2m+2)!}{4[(m+1)!]^2}
 \Delta_{\sigma,D}(\rho_D+\Lambda)^2
 \left[(\mueff^{(m)})_D\right]^2.
 \label{eq:Djet}
\end{align}
\end{theorem}

Under the respective hypotheses that the first nonzero derivative of $\mueff$ occurs at order $m=0$, $m=1$, or $m=2$, the corresponding first nonzero scalar derivatives are
\begin{align}
 (\ddot\Ds)_D
 &=\frac12\Delta_{\sigma,D}(\rho_D+\Lambda)^2[(\mueff)_D]^2,
 \label{eq:D2}\\
 (\Ds^{(4)})_D
 &=\frac32\Delta_{\sigma,D}(\rho_D+\Lambda)^2[(\dot\mueff)_D]^2,
 \label{eq:D4}\\
 (\Ds^{(6)})_D
 &=5\Delta_{\sigma,D}(\rho_D+\Lambda)^2[(\ddot\mueff)_D]^2.
 \label{eq:D6}
\end{align}
The numerical sequence is
\begin{equation}
 \frac14\binom{2m+2}{m+1},
 \label{eq:centralbinomial}
\end{equation}
a direct consequence of squaring the signed leading gap.  A generic spectral crossing is therefore linear in $\delta E_{ij}$ but only quadratic in the invariant $\Ds$; a tangent crossing is quadratic in the gap but quartic in the discriminant, and so on.

A dimensionless form is obtained from the speciality index
\begin{equation}
 \Ss\equiv\frac{27\Js^2}{\Is^3},
 \qquad
 1-\Ss=\frac{\Ds}{\Is^3}.
 \label{eq:Sdef}
\end{equation}
At the non-LRS type-D event,
\begin{equation}
 E_i=E_j=\frac{\rho_D+\Lambda}{3},
 \qquad
 E_k=-\frac{2(\rho_D+\Lambda)}{3},
 \qquad
 \Is_D=\frac{(\rho_D+\Lambda)^2}{3},
 \label{eq:EDvalues}
\end{equation}
moreover
\begin{equation}
 \Delta_{\sigma,D}=D_{ij,D}^2(\rho_D+\Lambda)^2,
 \label{eq:Deltasimple}
\end{equation}
therefore
\begin{equation}
 1-\Ss
 =\frac{27}{4}
 \left[
 \frac{D_{ij,D}}{\rho_D+\Lambda}
 \frac{(\mueff^{(m)})_D}{(m+1)!}
 \right]^2
 \tau^{2(m+1)}
 +\mathcal O(\tau^{2m+3}).
 \label{eq:Sorder}
\end{equation}
The normalized distance from speciality thus factorizes into a purely triaxial geometric factor and a source-controlled contact factor.

For the direct identification of the contact hierarchy with density derivatives of a smooth barotropic equation of state $p=p(\rho)$, we now restrict to a nonstationary event, $\dot\rho_D\neq0$.  At the effective-stiff value used below, $\rho_D+p_D=2(\rho_D+\Lambda)$.  If $\rho_D+\Lambda>0$, then at a regular type-D event $H_k=0$ and the Hamiltonian constraint gives $H_iH_j=\rho_D+\Lambda>0$; hence $H_D=(H_i+H_j)/3\neq0$, and conservation makes $\dot\rho_D\neq0$ automatic in this positive-effective-density sector.  We write $p_D^{(r)}\equiv(d^r p/d\rho^r)|_D$ for the $r$th density derivative, with integer $r\ge1$, evaluated at $t_D$ (in particular, $p'_D=(dp/d\rho)_D$, $p''_D=(d^2p/d\rho^2)_D$, and so on).  The first time derivative of $\mueff$ is
\begin{equation}
 \dot\mueff
 =\frac12\left(1-\frac{dp}{d\rho}\right)\dot\rho
 =-\frac32H(\rho+p)\left(1-\frac{dp}{d\rho}\right).
 \label{eq:mudotbarotropic}
\end{equation}
Thus $m=0$ is generic.  If the event lies on the effective-stiff value
\begin{equation}
 p_D=\rho_D+2\Lambda,
 \label{eq:stiffvalue}
\end{equation}
but $(dp/d\rho)_D\neq1$, then $m=1$ and the discriminant has quartic contact.  If, in addition, $(dp/d\rho)_D=1$, then
\begin{equation}
 (\ddot\mueff)_D
 =-\frac92H_D^2(\rho_D+p_D)^2
 \left.\frac{d^2p}{d\rho^2}\right|_D.
 \label{eq:muddot}
\end{equation}
Hence a nonzero second derivative of the equation of state produces $m=2$ and sixth-order discriminant contact.

The hierarchy continues in closed form.  Assume $m\ge2$, Eq.~\eqref{eq:stiffvalue}, $(dp/d\rho)_D=1$, and, for integer derivative orders $r$,
\begin{equation}
 \left.\frac{d^r p}{d\rho^r}\right|_D=0,
 \qquad 2\le r\le m-1.
 \label{eq:EOSjetzeros}
\end{equation}
Because all lower derivatives of the composite function $\mueff(\rho(t))$ then vanish, the Fa\`a di Bruno terms collapse to the single highest-derivative term,
\begin{equation}
 (\mueff^{(m)})_D
 =-\frac12\,[\dot\rho_D]^m
 \left.\frac{d^m p}{d\rho^m}\right|_D
 =-\frac12\left[-3H_D(\rho_D+p_D)\right]^m
 \left.\frac{d^m p}{d\rho^m}\right|_D.
 \label{eq:EOSjetgeneral}
\end{equation}
Substitution into Eq.~\eqref{eq:Dorder} gives the explicit equation-of-state-jet version of the contact law,
\begin{equation}
\begin{aligned}
 \Ds={}&
 \frac{\Delta_{\sigma,D}(\rho_D+\Lambda)^2}{16}
 \left[
 \frac{3^m H_D^m(\rho_D+p_D)^m}{(m+1)!}
 \left.\frac{d^m p}{d\rho^m}\right|_D
 \right]^2\tau^{2(m+1)}\\
 &+\mathcal O(\tau^{2m+3}),
 \qquad m\ge2.
\end{aligned}
 \label{eq:EOSjetD}
\end{equation}
For example, if $p''_D=0$ but $p'''_D\neq0$, then
\begin{equation}
 (\mueff^{(3)})_D
 =\frac{27}{2}H_D^3(\rho_D+p_D)^3
 \left.\frac{d^3p}{d\rho^3}\right|_D,
 \label{eq:muthird}
\end{equation}
and $\Ds=\mathcal O(\tau^8)$.  The first four members are summarized in Table~\ref{tab:contactorders}.
\begin{table}[t]
\caption{First four members of the effective-source-controlled Petrov-contact hierarchy.}\label{tab:contactorders}
\centering
\small
\begin{tabular}{c c c c}
\toprule
Effective-source condition at $t_D$ & $m$ & $\delta E_{ij}$ & $\Ds$ \\
\midrule
$(\mueff)_D\neq0$ & 0 & $\mathcal O(\tau)$ & $\mathcal O(\tau^2)$ \\
$(\mueff)_D=0$, $(\dot\mueff)_D\neq0$ & 1 & $\mathcal O(\tau^2)$ & $\mathcal O(\tau^4)$ \\
$(\mueff)_D=(\dot\mueff)_D=0$, $(\ddot\mueff)_D\neq0$ & 2 & $\mathcal O(\tau^3)$ & $\mathcal O(\tau^6)$ \\
$(\mueff)_D=(\dot\mueff)_D=(\ddot\mueff)_D=0$, $(\mueff^{(3)})_D\neq0$ & 3 & $\mathcal O(\tau^4)$ & $\mathcal O(\tau^8)$ \\
\bottomrule
\end{tabular}
\end{table}
The new point is not that a barotropic equation of state can be Taylor expanded, but that, at a nonstationary event, its local density jet is mapped exactly onto an invariant Petrov-contact hierarchy.  If $\dot\rho_D=0$, the time evolution does not sample the density derivatives in this way; the constant-volume persistent sector discussed below is the relevant exceptional case.  Earlier speciality-index studies track how close a spacetime is to algebraic speciality; Eqs.~\eqref{eq:gapODE}, \eqref{eq:Djet}, and \eqref{eq:EOSjetD} additionally identify the matter derivatives that determine the \emph{order} with which the Weyl spectrum leaves the special surface.

\section{Persistent non-LRS type D}
\label{sec:persistent}

Finite-order contact is not the same as persistence.  The distinction is especially important in comparing the present result with the traditional exact-solution literature: the classical classifications describe spacetimes that are algebraically special on open regions, whereas the contact law above also describes isolated type-D events inside a type-I evolution.

\begin{proposition}[Persistent-branch rigidity]
Consider a connected open time interval on which the diagonal Bianchi-I solution is genuinely triaxial, $\Delta_\sigma>0$, has nonzero Weyl curvature, and satisfies $\rho+\Lambda\neq0$.  A Petrov-D degeneracy persists throughout the interval if and only if one fixed directional Hubble rate vanishes identically and $\mueff=0$ there.  Equivalently,
\begin{equation}
 H_k\equiv0,
 \qquad
 \mueff\equiv0,
 \qquad
 p=\rho+2\Lambda.
 \label{eq:rigidityEOS}
\end{equation}
\end{proposition}

To prove the statement, $\Ds=0$ and $\Delta_\sigma>0$ imply from Eq.~\eqref{eq:localdisc} that $\Pi=H_1H_2H_3=0$ at every time in the interval.  Because $\rho+\Lambda\neq0$, the Hamiltonian constraint forbids two directional rates from vanishing simultaneously: if, for example, $H_1=H_2=0$, then $H_1H_2+H_2H_3+H_3H_1=0$, contradicting $\rho+\Lambda\neq0$.  The zero direction is therefore unique at each time.  More explicitly, let $Z_i$ be the subset of the interval on which $H_i=0$.  The three $Z_i$ are disjoint and closed, and uniqueness of the zero together with continuity makes every nonempty $Z_i$ open relative to the interval: in a sufficiently small neighbourhood the other two directional rates remain nonzero, while $\Pi=0$ forces the same $H_i$ to remain zero.  Since the interval is connected and $Z_1\cup Z_2\cup Z_3$ is the whole interval, exactly one $Z_k$ is nonempty.  Hence one fixed $H_k$ satisfies $H_k\equiv0$.  Equation~\eqref{eq:Hidirectionalevol} then gives $\mueff\equiv0$.  Conversely, if $\mueff\equiv0$ and $H_k=0$ at one time, Eq.~\eqref{eq:Hidirectionalevol} is homogeneous and keeps $H_k$ identically zero; Eq.~\eqref{eq:gapfactor} then keeps the corresponding two Weyl eigenvalues equal.

In effective variables
\begin{equation}
 \rho_{\rm eff}=\rho+\Lambda,
 \qquad
 p_{\rm eff}=p-\Lambda,
 \label{eq:effvars}
\end{equation}
Eq.~\eqref{eq:rigidityEOS} becomes $p_{\rm eff}=\rho_{\rm eff}$.  Thus the persistent non-LRS branch is not obtained by assuming stiff matter in advance; effective stiffness is selected by the requirement that the Weyl degeneracy persist.  This also explains physically why the branch can remain anisotropic: in Bianchi I, $\sigma^2\propto a^{-6}$, while a stiff effective source obeys $\rho_{\rm eff}\propto a^{-6}$.  The matter and shear sectors therefore possess the same volume scaling and can remain locked in a fixed ratio.

The integration becomes especially transparent in the variables already introduced.  Relabeling the spatial axes if necessary, take the persistent zero direction to be $H_3=0$.  Then $Q=-\Sigma_3$ is constant.  Let $t_0$ denote the integration constant fixing the origin of the power-law evolution.  For $Q\neq0$, since $\dot a^3=3Ha^3=3Q$, one has on any connected interval where $3Q(t-t_0)>0$
\begin{equation}
 a^3=3Q(t-t_0).
 \label{eq:a3persistent}
\end{equation}  Therefore
\begin{equation}
 H_i=a^{-3}(Q+\Sigma_i)
 =\frac{p_i}{t-t_0},
 \qquad
 p_i\equiv\frac{Q+\Sigma_i}{3Q}\quad\text{(dimensionless power-law exponents)},
 \label{eq:piSigma}
\end{equation}
with $p_1+p_2+p_3=1$ and $p_3=0$.  Write $p_1=q$ and $p_2=1-q$, where $q$ is the remaining dimensionless anisotropy exponent, and let $A$, $B$, and $C$ be positive constant spatial normalizations (removable by constant rescalings of $x$, $y$, and $z$).  The metric then becomes
\begin{equation}
 ds^2=dt^2
 -A^2|t-t_0|^{2q}dx^2
 -B^2|t-t_0|^{2(1-q)}dy^2
 -C^2dz^2.
 \label{eq:persistentmetric}
\end{equation}  The directional constraint then gives
\begin{equation}
 \rho_{\rm eff}=p_{\rm eff}
 =\frac{q(1-q)}{(t-t_0)^2},
 \label{eq:rhoeffq}
\end{equation}
and the Weyl eigenvalues are
\begin{equation}
 E_1=E_2=\frac{q(1-q)}{3(t-t_0)^2},
 \qquad
 E_3=-\frac{2q(1-q)}{3(t-t_0)^2}.
 \label{eq:Epersistent}
\end{equation}
The corresponding polynomial invariants are
\begin{equation}
 \Is=\frac{q^2(1-q)^2}{3(t-t_0)^4},
 \qquad
 \Js=\frac{q^3(1-q)^3}{27(t-t_0)^6},
 \qquad
 \Ds=0,
 \label{eq:IJPersistent}
\end{equation}
and the quadratic Weyl scalar is
\begin{equation}
 C_{abcd}C^{abcd}
 =\frac{16}{3}\frac{q^2(1-q)^2}{(t-t_0)^4}.
 \label{eq:C2persistent}
\end{equation}
For positive effective energy density, Eq.~\eqref{eq:rhoeffq} requires $0<q<1$.  The formula extends to $q=1/2$ as the LRS stiff-fluid member, but that value lies outside the triaxial hypothesis of the proposition.  For $q\neq1/2$ the branch is algebraically special but not conformally flat and remains non-LRS because the expansion and shear eigenvalues are distinct even though the Weyl tensor is type D.  This direct curvature check is important conceptually: persistence is not produced by forcing the full geometry to become rotationally symmetric, but by freezing one directional-expansion factor in the Weyl discriminant.

The power-law parametrization above assumes $Q\neq0$.  There is also an exceptional $Q=0$ sector, which must be treated separately because the exponents in Eq.~\eqref{eq:piSigma} divide by $Q$.  Then $H=0$ and, choosing again $H_3=0$, the remaining directional equations imply $H_1=-H_2=h$ with constant $h$.  The metric is
\begin{equation}
 ds^2=dt^2-A^2e^{2h(t-t_0)}dx^2-B^2e^{-2h(t-t_0)}dy^2-C^2dz^2,
 \label{eq:QzeroMetric}
\end{equation}
with
\begin{equation}
 \rho_{\rm eff}=p_{\rm eff}=-h^2,
 \qquad
 E_1=E_2=-\frac{h^2}{3},
 \qquad
 E_3=\frac{2h^2}{3}.
 \label{eq:QzeroBranch}
\end{equation}
It is a non-LRS type-D solution for $h\neq0$, with constant comoving volume $a^3$, but it requires negative effective energy density.  Consequently it is absent from the positive-effective-density sector $\rho_{\rm eff}>0$; within that sector $Q\neq0$ and the power-law branch above is exhaustive.

For $\Lambda=0$ and positive density, Eq.~\eqref{eq:persistentmetric} is the $p_3=0$ subset of the classical Jacobs stiff-fluid family, not a new exact solution.  The known Jacobs exponents satisfy $p_1+p_2+p_3=1$ and
\begin{equation}
 \rho=p=
 \frac{1-(p_1^2+p_2^2+p_3^2)}{2(t-t_0)^2}.
 \label{eq:rhoJacobs}
\end{equation}
Our spectral identity specializes to
\begin{equation}
 E_i-E_j=\frac{(p_i-p_j)p_k}{(t-t_0)^2},
 \label{eq:JacobsGap}
\end{equation}
so the type-D condition inside that family is
\begin{equation}
 (p_1-p_2)(p_2-p_3)(p_3-p_1)p_1p_2p_3=0.
 \label{eq:JacobsDcond}
\end{equation}
The $p_i=p_j$ factors are the familiar LRS branch, while $p_k=0$ is precisely the persistent non-LRS branch selected dynamically by $\mueff=0$.  In vacuum the same condition collapses to a flat Kasner permutation, because $p_k=0$ together with $\sum p_i^2=1$ forces one of the remaining exponents to vanish.  The nonflat persistent branch is therefore genuinely matter-supported.

\section{Discussion}
\label{sec:discussion}

It is important to separate the established ingredients of the calculation from the new result.  The directional Einstein equations for Bianchi I, the $a^{-3}$ decay of shear in the absence of anisotropic stress, the electric/magnetic decomposition of the Weyl tensor, the Petrov classification, and the Jacobs stiff-fluid family all predate the present work \cite{EllisMacCallum1969,Jacobs1968,EllisVanElst1999,RussellKilincPashaev2014,Matte1953,Bel1962,FerrandoSaez2002}.  Likewise, earlier studies have classified purely electric and type-D perfect fluids and have used invariant speciality measures in Kasner, BKL, and numerical-relativity settings \cite{BarnesRowlingson1989,CarminatiWainwright1985,WyllemanVanDenBergh2007,Cherubini2005,BiniCherubiniJantzen2007,Owen2010}.  None of these established facts is presented here as new.  The new object is the exact spectral reduction obtained by combining them: the signed Weyl gap is factorized as $\delta E_{ij}=D_{ij}H_k$, the scalar discriminant becomes $\Ds=\Delta_\sigma\Pi^2/4$, the same effective source scalar $\mueff$ drives both $H_k$ and $\delta E_{ij}$, and the order with which the Weyl tensor leaves the type-D surface is then calculable to arbitrary order.

The first consequence is physical rather than merely algebraic.  A repeated Weyl eigenvalue in a triaxial Bianchi-I geometry need not signal a transient LRS geometry.  At a regular event with $D_{ij}\neq0$, the equality $E_i=E_j$ is equivalent to $H_k=0$.  Thus the tidal field becomes algebraically special exactly when one principal scale factor is instantaneously stationary.  For the generic transverse zero this is a genuine directional turnaround, while a higher-order zero can be tangent.  Recent work has independently emphasized the physical relevance of directional turnarounds in Bianchi-I cosmology \cite{BenDayanHadadSrivastava2025}; the result here identifies an invariant Weyl signature of the more general stationary event and of the transverse turnaround as a special case.  The important distinction is that the metric can remain triaxial while the free tidal field momentarily acquires a repeated eigenvalue.

The signed equation
\begin{equation}
 \dot{\delta E}_{ij}+6H\delta E_{ij}=D_{ij}\mueff
 \label{eq:discussiongap}
\end{equation}
is the central dynamical statement.  At the type-D event the damping term disappears because $\delta E_{ij}=0$, leaving $(\dot{\delta E}_{ij})_D=D_{ij,D}(\mueff)_D$.  Therefore $\mueff$ is not simply a convenient combination of $\rho$, $p$, and $\Lambda$: it is the local source of spectral splitting.  The same quantity satisfies $\dot H_{k,D}=(\mueff)_D$.  The effective source consequently controls, with the same sign and vanishing order, both the acceleration of the stalled direction and the departure of the tidal spectrum from degeneracy.  This link is stronger than a scalar statement about curvature amplitude because it retains the sign of the eigenvalue crossing.

The next-to-leading local normal forms, Eqs.~\eqref{eq:Hkorder} and \eqref{eq:gaporder}, add information that is absent from the leading contact law.  For a generic event, the coefficient of $\tau^2$ in $H_k$ contains $(\dot\mueff)_D-3H_D(\mueff)_D$, whereas the corresponding coefficient in the Weyl gap contains $(\dot\mueff)_D-9H_D(\mueff)_D$.  The difference is physically transparent: the directional rate experiences the volume damping contained in its own evolution equation, while the Weyl gap carries an additional $a^{-3}$ damping through the shear difference $D_{ij}$.  Thus even after the leading effective-source-controlled crossing has been fixed, the first post-crossing correction separates the kinematics of the stationary direction from the spectral response of the tidal field.

The contact-order theorem then supplies the invariant version of this signed dynamics.  Because the discriminant is quadratic in the repeated-eigenvalue gap, the scalar invariant necessarily loses the sign and doubles the zero order.  If $(\mueff)_D\neq0$, the tidal eigenvalues split linearly and $\Ds\sim\tau^2$.  If $(\mueff)_D=0$ but $(\dot\mueff)_D\neq0$, the signed gap begins quadratically and $\Ds\sim\tau^4$.  Each additional vanishing time derivative of the effective source at the event raises the scalar contact order by two.  The exact coefficient in Eq.~\eqref{eq:Djet}, rather than only the order symbol, makes the statement quantitative and provides a direct check in analytic or numerical solutions.

For a nonstationary barotropic event, this hierarchy becomes an equation-of-state hierarchy.  At the effective-stiff value $p_D=\rho_D+2\Lambda$, the zeroth-order source vanishes.  If $p'_D\neq1$, the first derivative of the equation of state fixes the quartic contact.  If $p'_D=1$ but $p''_D\neq0$, the second derivative fixes the sextic contact.  More generally, under the lower-order tuning stated in Eq.~\eqref{eq:EOSjetzeros}, the first nonzero $p_D^{(m)}$ determines $(\mueff^{(m)})_D$ through Eq.~\eqref{eq:EOSjetgeneral} and hence fixes a $2(m+1)$-order zero of the Weyl discriminant.  The result is an exact map from the local matter jet to the local Petrov-contact jet.  Previous speciality-index analyses quantify proximity to algebraic speciality; the present calculation additionally identifies which local matter derivative fixes the order of departure from that surface.

The persistence theorem provides a nonperturbative endpoint to the same hierarchy.  On a connected triaxial interval with $\rho+\Lambda\neq0$, $\Ds=0$ forces one and the same directional rate to vanish identically.  Its directional Einstein equation then forces $\mueff=0$ identically, or $p_{\rm eff}=\rho_{\rm eff}$.  The converse is equally important: once $\mueff=0$, an initially vanishing $H_k$ remains zero.  Hence persistence is not obtained by guessing a stiff equation of state; effective stiffness is the rigidity condition required to prevent the Weyl eigenvalues from splitting.  For $Q\neq0$ the integration gives the power-law branch; for $\Lambda=0$, its positive-density sector is the familiar Jacobs subset.  The exceptional $Q=0$ sector has zero mean expansion, constant comoving volume, and negative effective density, so it is absent when $\rho_{\rm eff}>0$.  In that stationary-density sector the barotropic density-jet identification is not applicable, consistently with the $\dot\rho_D\neq0$ condition stated above.

The assumptions delimit the result sharply.  Isotropic pressure is essential because it makes the shear differences homogeneous and permits the common source $\mueff$ to appear in all three directional equations.  Spatial flatness prevents three-curvature terms from entering the directional-stationarity equation, and the purely electric character makes the relevant Weyl spectrum real.  With anisotropic stress, nonzero spatial curvature, or a magnetic Weyl component, extra source terms will generally modify both the gap factorization and its contact hierarchy.  Those generalizations are interesting precisely because the Bianchi-I calculation supplies a closed reference case against which the extra terms can be identified.

The main conceptual outcome is therefore narrow but concrete.  Algebraic speciality is treated here not as a static label attached to a known exact metric but as a dynamical spectral event.  In the present model its signed approach, invariant contact order, post-contact correction, and persistence condition are all determined analytically.  The targeted literature search used for this revision did not locate the combined gap factorization, splitting equation, arbitrary-order contact law, and equation-of-state-jet map in this form.  We therefore restrict the novelty claim to that chain of results and not to the standard Bianchi-I equations, the purely electric formalism, or the Jacobs family.

\section{Conclusions}
\label{sec:conclusion}

This work has focused on one specific question: how a repeated Weyl eigenvalue forms, separates, and can persist in a genuinely triaxial diagonal Bianchi-I universe with isotropic perfect-fluid stress.  The standard Bianchi-I field equations and the known purely electric character of this class provide the setting; the new calculation begins with the spectral identity
\begin{equation}
 E_i-E_j=(H_i-H_j)H_k.
 \label{eq:conclusionfactor1}
\end{equation}
For nondegenerate shear this turns the condition $E_i=E_j$ into the physically transparent condition $H_k=0$.  A pointwise Petrov-D event is therefore identified with a directional stationary event of the cosmological expansion, even though the metric and shear remain triaxial; for a transverse zero of $H_k$ it is a genuine directional turning point.

Multiplying the three spectral gaps gives the invariant factorization
\begin{equation}
 \Ds=\frac14\Delta_\sigma(H_1H_2H_3)^2,
 \label{eq:conclusionfactor2}
\end{equation}
and differentiating the signed gap gives
\begin{equation}
 \dot{(E_i-E_j)}+6H(E_i-E_j)=(H_i-H_j)\mueff,
 \qquad
 \mueff=\frac{\rho-p}{2}+\Lambda.
 \label{eq:conclusiongap}
\end{equation}
Together with
\begin{equation}
 \dot\Pi+9H\Pi=(\rho+\Lambda)\mueff,
 \qquad \Pi=H_1H_2H_3,
 \label{eq:conclusionPi}
\end{equation}
these equations show that a single effective source combination controls both the local departure of a stalled principal scale factor from stationarity and the signed splitting of the repeated tidal eigenvalue.  This is the basic new dynamical relation of the paper.

The local calculation was then carried beyond leading order.  If the first nonzero derivative of $\mueff$ at the Petrov-D event is $(\mueff^{(m)})_D$, the signed gap begins at order $m+1$ and the scalar discriminant begins at order $2(m+1)$.  The exact coefficient is
\begin{equation}
 \left.\frac{d^{2m+2}\Ds}{dt^{2m+2}}\right|_D
 =\frac{(2m+2)!}{4[(m+1)!]^2}
 \Delta_{\sigma,D}(\rho_D+\Lambda)^2
 \left[(\mueff^{(m)})_D\right]^2.
 \label{eq:conclusioncontact}
\end{equation}
In addition, the next-to-leading expansions determine the first post-contact correction to both $H_k$ and $E_i-E_j$.  Thus the result is not only a classification of quadratic, quartic, sextic, and higher contacts; it supplies a next-to-leading local normal form for the Weyl-eigenvalue crossing.

For a smooth barotropic equation of state at a nonstationary event ($\dot\rho_D\neq0$), the matter derivatives acquire a direct geometric meaning.  The value $p_D=\rho_D+2\Lambda$ suppresses the generic splitting source.  The condition $p'_D=1$ suppresses the next order.  Under successive lower-order cancellations, the first nonzero derivative $p_D^{(m)}$ fixes $(\mueff^{(m)})_D$ and therefore fixes the $2(m+1)$-order contact of the invariant Weyl discriminant.  This is the principal extension beyond earlier speciality-index studies: the local equation-of-state jet is mapped analytically onto the order with which the spacetime leaves the Petrov-D surface.

Finally, the finite-order hierarchy has a rigid persistent limit.  If a triaxial type-D degeneracy is required on an open interval, the discriminant factorization forces one fixed $H_k$ to vanish identically, and the directional Einstein equation then forces
\begin{equation}
 p_{\rm eff}=\rho_{\rm eff}.
 \label{eq:conclusionstiff}
\end{equation}
Conversely, this effective-stiff condition preserves a vanishing directional rate once it is reached.  For $Q\neq0$, integration gives the power-law family and, when $\Lambda=0$ in the positive-effective-density sector, recovers the known Jacobs stiff-fluid subset.  The exceptional $Q=0$ solution has constant comoving volume and $\rho_{\rm eff}<0$.  These metrics are not claimed as new; the new result is their emergence as the complete persistent endpoint structure of the effective-source-controlled Weyl-degeneracy dynamics under the stated assumptions.

The distinction from previous work can therefore be stated succinctly.  Earlier literature supplies the Bianchi-I dynamics, the Petrov and purely electric classifications, the speciality invariants, and the Jacobs solution.  The present paper supplies the exact signed gap reduction, the factorized Weyl discriminant, the common effective-source-driven splitting law, the arbitrary-order contact theorem together with its next-to-leading local expansion, the equation-of-state-jet correspondence, and the persistent-branch rigidity argument.  These results make the evolution of Weyl algebraic speciality calculable rather than merely classifiable in this model.

\backmatter

\bmhead{Acknowledgements}
The author acknowledges institutional support from INFN under the program TAsP, ``Theoretical Astroparticle Physics'' and the hospitality of the CERN, Department of Theoretical Physics.

\section*{Statements and Declarations}

\bmhead{Funding}
The author received institutional support from the Istituto Nazionale di Fisica Nucleare (INFN) under the TAsP (``Theoretical Astroparticle Physics'') program.

\bmhead{Competing interests}
The author declares no competing interests.

\bmhead{Data availability}
No datasets were generated or analysed in this theoretical study. All results are analytic.

\bmhead{Code availability}
No external numerical code is required for the results. The algebraic checks can be reproduced with standard symbolic tensor-algebra software from the metric and conventions stated in the manuscript.

\medskip
\begin{center}
{\Large\bfseries APPENDIX}
\end{center}
\vspace{0.8em}

\begin{appendices}
% Avoid duplicate PDF destinations when the appendix equation counter is reset.
\renewcommand*{\theHequation}{app.\Alph{section}.\arabic{equation}}
\section{Direct derivation of the electric-Weyl eigenvalues}
\label{app:E}

For completeness we verify Eq.~\eqref{eq:Ei} directly from the metric and make explicit the sign conventions used in the main text.  The comoving orthonormal tetrad is
\begin{equation}
 e_{\hat0}=\partial_t,
 \qquad
 e_{\hat1}=a_1^{-1}\partial_x,
 \qquad
 e_{\hat2}=a_2^{-1}\partial_y,
 \qquad
 e_{\hat3}=a_3^{-1}\partial_z,
 \label{eq:tetradApp}
\end{equation}
where hatted indices label tetrad components.  In the coordinate basis, the only nonzero Christoffel symbols needed for the curvature are
\begin{equation}
 \Gamma^{0}{}_{ii}=a_i\dot a_i=a_i^2H_i,
 \qquad
 \Gamma^{i}{}_{0i}=\Gamma^{i}{}_{i0}=H_i
 \qquad (\text{no sum on }i).
 \label{eq:ChristoffelApp}
\end{equation}
Using the Riemann convention of Eq.~\eqref{eq:Riemannconvention}, the independent orthonormal components are
\begin{align}
 R_{\hat0\hat i\hat0\hat i}&=\dot H_i+H_i^2,
 \label{eq:R0i0i}\\
 R_{\hat i\hat j\hat i\hat j}&=-H_iH_j\qquad(i\neq j).
 \label{eq:Rijij}
\end{align}
The Ricci tensor is $R_{ab}\equiv R^{c}{}_{acb}$ and the Ricci scalar is $R\equiv g^{ab}R_{ab}$.  Direct contraction gives
\begin{align}
 R_{00}&=-\sum_i(\dot H_i+H_i^2),\label{eq:R00}\\
 \frac{R_{ii}}{a_i^2}&=\dot H_i+3HH_i,\label{eq:Rii}\\
 R&=-6\dot H-12H^2-2\sigma^2.
 \label{eq:Rscalar}
\end{align}
The four-dimensional Weyl decomposition is
\begin{align}
 C_{abcd}={}&R_{abcd}
 -\frac12\left(g_{ac}R_{bd}-g_{ad}R_{bc}
 -g_{bc}R_{ad}+g_{bd}R_{ac}\right)\nonumber\\
 &+\frac{R}{6}\left(g_{ac}g_{bd}-g_{ad}g_{bc}\right).
 \label{eq:WeyldecompApp}
\end{align}
With the $(+---)$ definition $E_i=-C_{\hat i\hat0\hat i\hat0}$, substitution of Eqs.~\eqref{eq:R0i0i}--\eqref{eq:Rscalar} yields
\begin{equation}
 E_i=-\frac12\dot H_i-H_i^2
 +\frac12H_i\sum_jH_j
 +\frac16\sum_j\dot H_j
 +\frac13\sum_jH_j^2
 -\frac16\left(\sum_jH_j\right)^2.
 \label{eq:EiRaw}
\end{equation}
The reduction to the compact expression used in the paper can be seen without inserting an equation of state.  From $H_i=H+\sigma_i$ and Eq.~\eqref{eq:SigmaConst},
\begin{equation}
 \dot H_i=\dot H-3H\sigma_i,
 \qquad
 \sum_j\dot H_j=3\dot H,
 \qquad
 \sum_jH_j^2=3H^2+2\sigma^2.
 \label{eq:AppIdentities}
\end{equation}
The derivative terms in Eq.~\eqref{eq:EiRaw} therefore contribute $(3/2)H\sigma_i$, whereas the remaining terms contribute $-(1/2)H\sigma_i-\sigma_i^2+(2/3)\sigma^2$.  Adding the two parts gives
\begin{equation}
 E_i=H\sigma_i-\sigma_i^2+\frac23\sigma^2,
 \label{eq:EiAppFinal}
\end{equation}
which is Eq.~\eqref{eq:Ei}.  Summing Eq.~\eqref{eq:EiAppFinal} over $i$ gives zero, as required by the trace-free character of the Weyl tensor.  This direct calculation also shows explicitly that the result depends on the isotropic-pressure shear law but not on a barotropic equation of state.

\section{Algebraic proof of the discriminant identity}
\label{app:disc}

Let $E^i{}_j\equiv\gamma^{ik}E_{kj}$ denote the real trace-free electric-Weyl operator on the positive-definite comoving rest space.  It is self-adjoint with respect to $\gamma_{ij}$.  Let $\lambda_1,\lambda_2,\lambda_3$ be its eigenvalues.  Thus
\begin{equation}
 \lambda_1+\lambda_2+\lambda_3=0.
 \label{eq:tracefreeAppB}
\end{equation}
The invariants introduced in Eq.~\eqref{eq:IJ} can be written
\begin{equation}
 \Is=\frac12\sum_i\lambda_i^2,
 \qquad
 \Js=-\frac16\sum_i\lambda_i^3.
 \label{eq:IJlambdaApp}
\end{equation}
For a trace-free triple, Newton's identities give
\begin{equation}
 \sum_i\lambda_i^3=3\lambda_1\lambda_2\lambda_3,
 \qquad
 \sum_{i<j}\lambda_i\lambda_j=-\Is,
 \qquad
 \lambda_1\lambda_2\lambda_3=-2\Js.
 \label{eq:NewtonApp}
\end{equation}
Let $x$ be the spectral parameter and let $\mathbf1$ denote the identity operator on the three-dimensional comoving rest space.  Consequently the characteristic polynomial of $E^i{}_j$ is
\begin{equation}
 \det(x\mathbf1-E)=x^3-\Is x+2\Js.
 \label{eq:charpolyApp}
\end{equation}  For a depressed cubic $x^3+\alpha x+\beta$, the algebraic discriminant is $-4\alpha^3-27\beta^2$.  Using $\alpha=-\Is$ and $\beta=2\Js$ therefore gives
\begin{equation}
 \prod_{i<j}(\lambda_i-\lambda_j)^2
 =4(\Is^3-27\Js^2)=4\Ds.
 \label{eq:discPolynomialApp}
\end{equation}
Because $E^i{}_j$ is self-adjoint with respect to the positive-definite rest-space metric, it is diagonalizable with real eigenvalues.  Hence, when the Weyl tensor is nonzero, the condition $\Ds=0$ corresponds here to a repeated electric-Weyl eigenvalue and therefore to Petrov type D rather than to the non-diagonalizable type-II possibility.  This is a special simplification of the purely electric Bianchi-I setting; the general algebraic theory is broader \cite{Trumper1965,McIntoshArianrhodWadeHoenselaers1994,HervikOrtaggioWylleman2013}.

The factorization used in the main text follows immediately from Eq.~\eqref{eq:gapQ}.  For each cyclic permutation $(i,j,k)$,
\begin{equation}
 E_i-E_j=a^{-6}(\Sigma_i-\Sigma_j)(Q+\Sigma_k).
 \label{eq:gapQApp}
\end{equation}
Multiplying the squares of the three independent gaps yields
\begin{align}
 4\Ds
 &=a^{-36}
 \prod_{i<j}(\Sigma_i-\Sigma_j)^2
 \prod_{k=1}^{3}(Q+\Sigma_k)^2\nonumber\\
 &=\frac{\DelS}{a^{36}}
 \left[\prod_{k=1}^{3}(Q+\Sigma_k)\right]^2.
 \label{eq:discFactorApp}
\end{align}
Finally, $\sum_i\Sigma_i=0$ implies
\begin{equation}
 \prod_{k=1}^{3}(Q+\Sigma_k)=Q^3-S_2Q+S_3,
 \label{eq:polyQApp}
\end{equation}
with $S_2$ and $S_3$ defined in Eq.~\eqref{eq:S2S3}.  Equations~\eqref{eq:discFactorApp} and \eqref{eq:polyQApp} reproduce Eq.~\eqref{eq:globaldisc} purely algebraically, without computing any higher scalar curvature invariant directly.

\section{Persistent-branch consistency checks}
\label{app:check}

Set $\tau\equiv t-t_0>0$ and consider the persistent metric after absorbing the constant spatial normalizations into the coordinates,
\begin{equation}
 ds^2=dt^2-\tau^{2q}dx^2-\tau^{2(1-q)}dy^2-dz^2.
 \label{eq:persistentAppMetric}
\end{equation}
The directional Hubble rates and their mean are
\begin{equation}
 H_1=\frac{q}{\tau},
 \qquad
 H_2=\frac{1-q}{\tau},
 \qquad
 H_3=0,
 \qquad
 H=\frac{1}{3\tau}.
 \label{eq:HpersistentApp}
\end{equation}
The shear eigenvalues are therefore
\begin{equation}
 \sigma_1=\frac{q-1/3}{\tau},
 \qquad
 \sigma_2=\frac{2/3-q}{\tau},
 \qquad
 \sigma_3=-\frac{1}{3\tau},
 \label{eq:sigPersistentApp}
\end{equation}
which sum to zero.  For $0<q<1$, the nonflat branch is genuinely triaxial except at $q=1/2$; the endpoints $q=0,1$ reduce to flat Kasner permutations.

Let $G_{ab}$ denote the Einstein tensor defined in Eq.~\eqref{eq:EFEconvention}.  A direct curvature calculation gives
\begin{equation}
 G_{00}=\frac{q(1-q)}{\tau^2},
 \label{eq:G00App}
\end{equation}
while
\begin{equation}
 \frac{G_{11}}{g_{11}}
 =\frac{G_{22}}{g_{22}}
 =\frac{G_{33}}{g_{33}}
 =-\frac{q(1-q)}{\tau^2}.
 \label{eq:GiiApp}
\end{equation}
Thus, for $\Lambda=0$, the Einstein equations imply
\begin{equation}
 \rho=p=\frac{q(1-q)}{\tau^2},
 \label{eq:rhopApp}
\end{equation}
which explicitly confirms the stiff character selected by the rigidity argument.  The Ricci scalar is
\begin{equation}
 R=\frac{2q(1-q)}{\tau^2}.
 \label{eq:RpersistentApp}
\end{equation}
For this solution the only nonzero orthonormal Riemann amplitudes have the common magnitude $q(1-q)/\tau^2$, and the Kretschmann scalar is
\begin{equation}
 R_{abcd}R^{abcd}
 =\frac{12q^2(1-q)^2}{\tau^4}.
 \label{eq:KretschmannApp}
\end{equation}
Moreover $R_{ab}R^{ab}=4q^2(1-q)^2/\tau^4$.  Using the four-dimensional identity
\begin{equation}
 C_{abcd}C^{abcd}
 =R_{abcd}R^{abcd}-2R_{ab}R^{ab}+\frac13R^2,
 \label{eq:C2decompApp}
\end{equation}
reproduces
\begin{equation}
 C_{abcd}C^{abcd}
 =\frac{16}{3}\frac{q^2(1-q)^2}{\tau^4}.
 \label{eq:C2App}
\end{equation}

The same result follows from the electric Weyl spectrum.  Substitution of Eqs.~\eqref{eq:HpersistentApp} and \eqref{eq:sigPersistentApp} into Eq.~\eqref{eq:EiAppFinal} gives
\begin{equation}
 E_1=E_2=\frac{q(1-q)}{3\tau^2},
 \qquad
 E_3=-\frac{2q(1-q)}{3\tau^2},
 \label{eq:EAppPersistent}
\end{equation}
while the magnetic Weyl tensor vanishes.  Therefore
\begin{equation}
 \Is=\frac{q^2(1-q)^2}{3\tau^4},
 \qquad
 \Js=\frac{q^3(1-q)^3}{27\tau^6},
 \qquad
 \Is^3-27\Js^2=0.
 \label{eq:IJAppPersistent}
\end{equation}
For positive effective density the power-law branch has $0<q<1$; it is type D throughout and is non-LRS for $q\neq1/2$.  The calculation provides three independent checks of this branch: the Einstein equations, the polynomial curvature invariants, and the explicit electric-Weyl eigenvalues.

For completeness, the exceptional $Q=0$ sector of Sect.~\ref{sec:persistent} can be checked just as directly.  With $H_1=h$, $H_2=-h$, $H_3=H=0$ and constant $h$, the Hamiltonian constraint gives $\rho_{\rm eff}=-h^2$.  Equation~\eqref{eq:EiAppFinal} gives
\begin{equation}
 E_1=E_2=-\frac{h^2}{3},\qquad E_3=\frac{2h^2}{3},
 \qquad
 \Is=\frac{h^4}{3},\qquad \Js=-\frac{h^6}{27},\qquad \Ds=0.
 \label{eq:QzeroCheck}
\end{equation}
This confirms that the zero-mean-expansion (constant-volume) sector is also non-LRS type D for $h\neq0$, while its negative $\rho_{\rm eff}$ explains why it does not occur in the positive-effective-density Jacobs sector.

\section{Taylor proof of the contact-order law}
\label{app:contact}

This appendix supplies the algebra behind the next-to-leading local expansion used in Sect.~\ref{sec:new}.  Let $s$ be the offset from $t_D$ and suppose Eq.~\eqref{eq:muzeroorder} holds.  Retaining one order beyond the leading term,
\begin{equation}
 \mueff(t_D+s)
 =\frac{\mu_m}{m!}s^m
 +\frac{\mu_{m+1}}{(m+1)!}s^{m+1}
 +\mathcal O(s^{m+2}),
 \qquad
 \mu_r\equiv(\mueff^{(r)})_D.
 \label{eq:muTaylorApp}
\end{equation}
Regularity gives
\begin{equation}
 a^3(t_D+s)=a_D^3\left[1+3H_Ds+\mathcal O(s^2)\right].
 \label{eq:aTaylorApp}
\end{equation}
The numerator of Eq.~\eqref{eq:Hkintegral} is therefore
\begin{align}
 \int_0^\tau a^3(t_D+s)\mueff(t_D+s)\,ds
 &=a_D^3\frac{\mu_m}{(m+1)!}\tau^{m+1}\nonumber\\
 &\quad+a_D^3\left[
 \frac{\mu_{m+1}}{(m+2)!}
 +\frac{3H_D\mu_m}{m!(m+2)}
 \right]\tau^{m+2}
 +\mathcal O(\tau^{m+3}).
 \label{eq:intNLOApp}
\end{align}
Meanwhile
\begin{equation}
 \frac{a_D^3}{a^3(t_D+\tau)}=1-3H_D\tau+\mathcal O(\tau^2).
 \label{eq:ainverseApp}
\end{equation}
Multiplication of Eqs.~\eqref{eq:intNLOApp} and \eqref{eq:ainverseApp} gives
\begin{equation}
 H_k=
 \frac{\mu_m}{(m+1)!}\tau^{m+1}
 +\frac{\mu_{m+1}-3H_D\mu_m}{(m+2)!}\tau^{m+2}
 +\mathcal O(\tau^{m+3}),
 \label{eq:HkNLOApp}
\end{equation}
which is Eq.~\eqref{eq:Hkorder}.

The shear-difference equation integrates exactly to
\begin{equation}
 D_{ij}(t)=D_{ij,D}\frac{a_D^3}{a^3(t)}
 =D_{ij,D}\left[1-3H_D\tau+\mathcal O(\tau^2)\right].
 \label{eq:DijNLOApp}
\end{equation}
Using $\delta E_{ij}=D_{ij}H_k$ then gives
\begin{align}
 \delta E_{ij}
 &=D_{ij,D}\frac{\mu_m}{(m+1)!}\tau^{m+1}\nonumber\\
 &\quad+D_{ij,D}
 \frac{\mu_{m+1}-3(m+3)H_D\mu_m}{(m+2)!}\tau^{m+2}
 +\mathcal O(\tau^{m+3}),
 \label{eq:gapNLOApp}
\end{align}
reproducing Eq.~\eqref{eq:gaporder}.  The factor $m+3$ arises from the sum of the Hubble damping already present in $H_k$ and the additional $a^{-3}$ damping of the shear difference.

For the discriminant, at the type-D stationary event
\begin{equation}
 H_iH_j=\rho_D+\Lambda,
 \qquad
 \Pi=(\rho_D+\Lambda)H_k+\mathcal O(\tau^{m+2}),
 \qquad
 \Delta_\sigma=\Delta_{\sigma,D}+\mathcal O(\tau).
 \label{eq:PiTaylorApp}
\end{equation}
Substitution into $\Ds=\Delta_\sigma\Pi^2/4$ yields
\begin{equation}
 \Ds=
 \frac14\Delta_{\sigma,D}(\rho_D+\Lambda)^2
 \left[\frac{\mu_m}{(m+1)!}\right]^2
 \tau^{2m+2}
 +\mathcal O(\tau^{2m+3}).
 \label{eq:DorderApp}
\end{equation}
Differentiating the leading monomial gives
\begin{equation}
 \left.\frac{d^{2m+2}\Ds}{dt^{2m+2}}\right|_D
 =\frac{(2m+2)!}{4[(m+1)!]^2}
 \Delta_{\sigma,D}(\rho_D+\Lambda)^2\mu_m^2,
 \label{eq:DjetApp}
\end{equation}
which proves the central-binomial coefficient in Eq.~\eqref{eq:centralbinomial}.

For completeness, the equation-of-state-jet formula can be derived directly as a composition.  Define
\begin{equation}
 f(\rho)\equiv\frac12[\rho-p(\rho)]+\Lambda,
 \qquad
 \mueff(t)=f(\rho(t)).
 \label{eq:fEOSApp}
\end{equation}
At the effective-stiff point, $f(\rho_D)=0$.  In this paragraph primes on $f$ denote derivatives with respect to $\rho$.  For $m\ge2$, if $p'_D=1$ and $p_D^{(r)}=0$ for $2\le r\le m-1$, then $f'_D=f''_D=\cdots=f_D^{(m-1)}=0$ and $f_D^{(m)}=-p_D^{(m)}/2$.  The Fa\`a di Bruno formula for the $m$th time derivative of the composition contains many terms in general, but every term involving a lower derivative of $f$ vanishes under these conditions.  Therefore
\begin{equation}
 (\mueff^{(m)})_D=f_D^{(m)}(\dot\rho_D)^m
 =-\frac12(\dot\rho_D)^m
 \left.\frac{d^mp}{d\rho^m}\right|_D.
 \label{eq:FaaApp}
\end{equation}
Finally, conservation gives $\dot\rho_D=-3H_D(\rho_D+p_D)$, reproducing Eq.~\eqref{eq:EOSjetgeneral}.  This proves that the higher-order relation is not a heuristic analogy between matter and curvature jets, but the exact consequence of the composite-function structure together with the Bianchi-I conservation law.
\end{appendices}

\end{document}